\documentclass[linenumber]{aa}  

\usepackage{graphicx}
\usepackage{txfonts}
\usepackage{lipsum}
\usepackage{subcaption}         
\usepackage{lscape}             
\usepackage{placeins}           
\usepackage{amsmath}
\usepackage{physics}
\usepackage{xcolor}
\usepackage{hyperref}

\definecolor{LinkNavy}{HTML}{24476B}
\definecolor{CiteBlue}{HTML}{2676C9}
\definecolor{URLViolet}{HTML}{745B91}

\hypersetup{
    colorlinks=true,
    linkcolor=LinkNavy,
    citecolor=CiteBlue,
    urlcolor=URLViolet
}

\newcommand{\revcolor}{red}
\renewcommand{\revcolor}{.}  

\begin{document}

   \title{Expedited growth of intermediate-mass black holes fed by repeated tidal disruption of stars}


%
%
%

   \author{Yanlong Shi\inst{1,2}\corrauth{yanlong.shi@uni-heidelberg.de}        
        }

   \institute{Universität Heidelberg, Zentrum für Astronomie, Institut für Theoretische Astrophysik, Albert-Ueberle-Str. 2, 69120 Heidelberg, Germany
   \and Canadian Institute for Theoretical Astrophysics, University of Toronto, Toronto, ON M5S 3H8, Canada}

   \date{Received September 30, 20XX}

 
  \abstract
   {}
   {Intermediate-mass black holes (IMBHs) at high redshift are candidate ``seeds'' of supermassive black holes (SMBHs). Dense globular clusters can be the environment for IMBH formation, where runaway stellar and black hole collisions may ultimately produce a central IMBH. We investigate how efficiently such an IMBH can grow through repeated tidal disruption events (TDEs), and how this growth is affected by a gaseous envelope built up from the debris of disrupted stars.} 
   {We perform loss-cone calculations of the rate at which stars feed the IMBH, considering the self-built gaseous envelope. }
   {Gas friction and tidal capture dominate over two-body relaxation for tightly bound orbits. For a $10^3$--$10^4\,\rm M_\odot$ IMBH in our fiducial cluster model, the mass-feeding rate is $\sim 10^{-4}\,\rm M_\odot\,yr^{-1}$ without gas and increases by a factor of $\sim 3$--5 when the envelope mass is comparable to the IMBH mass. Stars more massive than the mean stellar mass dominate the mass supply. Strong mass segregation and binaries can raise the mass-feeding rate. The resulting accretion is super-Eddington for $M_{\rm BH}\lesssim 10^4\,\rm M_\odot$ but sub-Eddington for $M_{\rm BH}\sim 10^7\,\rm M_\odot$. If stars captured by the envelope are ablated, the observable TDE rate is suppressed by a factor of $\sim 3$--6.}
   {Repeated TDEs, aided by a self-built gaseous envelope, can grow IMBHs rapidly in dense high-redshift nuclear star clusters without any external gas supply, but this channel is inefficient for the later growth of SMBHs. The resulting dense, optically thick, quasi-spherical envelope around a super-Eddington IMBH resembles some proposed models of the JWST ``little red dots.'' }

   \keywords{quasars: supermassive black holes --
                Accretion, accretion disks --
                Galaxies: star clusters: general
               }

   \maketitle
   \nolinenumbers

\section{Introduction}

Intermediate-mass black holes (IMBHs; $\sim 10^2$--$10^5\,\rm M_\odot$) lie in the gap between supermassive black holes (SMBHs) and stellar-mass BHs \citep{GreeneStraderHo_2020ARA&A..58..257G}. IMBHs form in several possible scenarios, e.g., direct collapse of pristine, atomic-cooling gas \citep{Rees_1984ARA&A..22..471R,BrommLoeb_2003ApJ...596...34B,ChonOmukai_2020MNRAS.494.2851C}, and remnants of Pop~III stars \citep{MadauRees_2001ApJ...551L..27M,VolonteriRees_2005ApJ...633..624V}. Of particular interest here is that in dense stellar clusters and proto-bulges, runaway collisions of stars can produce a supermassive star of $\sim 10^4$--$10^5\,\rm M_\odot$ that subsequently leaves behind an IMBH of $\sim 10^3$--$10^4 \,\rm M_\odot$~\citep[e.g.,][]{PortegiesZwartBaumgardtHut_2004Natur.428..724P,GurkanFreitagRasio_2004ApJ...604..632G,SakuraiYoshidaFujii_2017MNRAS.472.1677S,KremerSperaBecker_2020ApJ...903...45K,ShiGrudicHopkins_2021MNRAS.505.2753S,RantalaNaabLahen_2024MNRAS.531.3770R}. 

However, the existence of $z\gtrsim 7$ SMBHs \citep{BanadosVenemansMazzucchelli_2018Natur.553..473B,WangYangFan_2021ApJ...907L...1W} require these seeds to grow rapidly. A widely explored possibility is mass growth through gas accretion \citep[e.g.,][]{VolonteriRees_2005ApJ...633..624V,ReganDownesVolonteri_2019MNRAS.486.3892R,ShiKremerGrudic_2023MNRAS.518.3606S}, though this accretion is regulated by feedback from stars \citep[e.g.,][]{DuboisVolonteriSilk_2015MNRAS.452.1502D,HabouzitVolonteriDubois_2017MNRAS.468.3935H,PartmannNaabLahen_2025MNRAS.537..956P,ShiMurray_2026ApJ..1004..108S} and BHs \citep[e.g.,][]{AlvarezWiseAbel_2009ApJ...701L.133A,ShiKremerHopkins_2024A&A...691A..24S}. Given the cosmological evolution of BHs, gas accretion should be the predominant source of mass supply to IMBHs \citep{YuTremaine_2002MNRAS.335..965Y}.

For IMBHs residing at the centers of globular clusters, tidal disruption of stars could be another source of mass supply \citep{MilosavljevicMerrittHo_2006ApJ...652..120M,AlexanderBar-Or_2017NatAs...1E.147A,LeeKimOh_2023ApJ...943...77L,WangMaLi_2025ApJ...990..160W,WangMaWu_2026arXiv260903701W,WangWangMa_2026arXiv260912619W}. This channel becomes efficient when the relaxation time of stars within the IMBH's sphere of influence is shorter than the cluster age \citep{SakuraiYoshidaFujii_2019MNRAS.484.4665S,RizzutoNaabRantala_2023MNRAS.521.2930R}. A star can add to the IMBH's mass through a tidal disruption event (TDE) in which part of its debris is accreted. In dense star clusters, the classical mechanism that drives stars into TDEs is two-body relaxation, which gradually changes a star's orbit until its pericenter falls within the tidal disruption radius \citep{CohnKulsrud_1978ApJ...226.1087C}. However, for an SMBH surrounded by the accretion disk of an active galactic nucleus, previous studies \citep{MacLeodLin_2020ApJ...889...94M,WangLinZhang_2024ApJ...962L...7W} found that gas--star friction (hereafter gas friction), which arises from each star's gravity and geometric cross section, can alter stellar orbits so much that stars are captured by the disk and join the accretion flow. Similarly, gas friction can lead to the engulfment of giant planets by their host stars \citep{O'ConnorBildstenCantiello_2023ApJ...950..128O} and to enhanced rates of extreme-mass-ratio inspirals \citep{PanYang_2021PhRvD.103j3018P,BroggiBortolasBonetti_2022MNRAS.514.3270B}.

\begin{figure*}
    \centering
    \includegraphics[width=\linewidth]{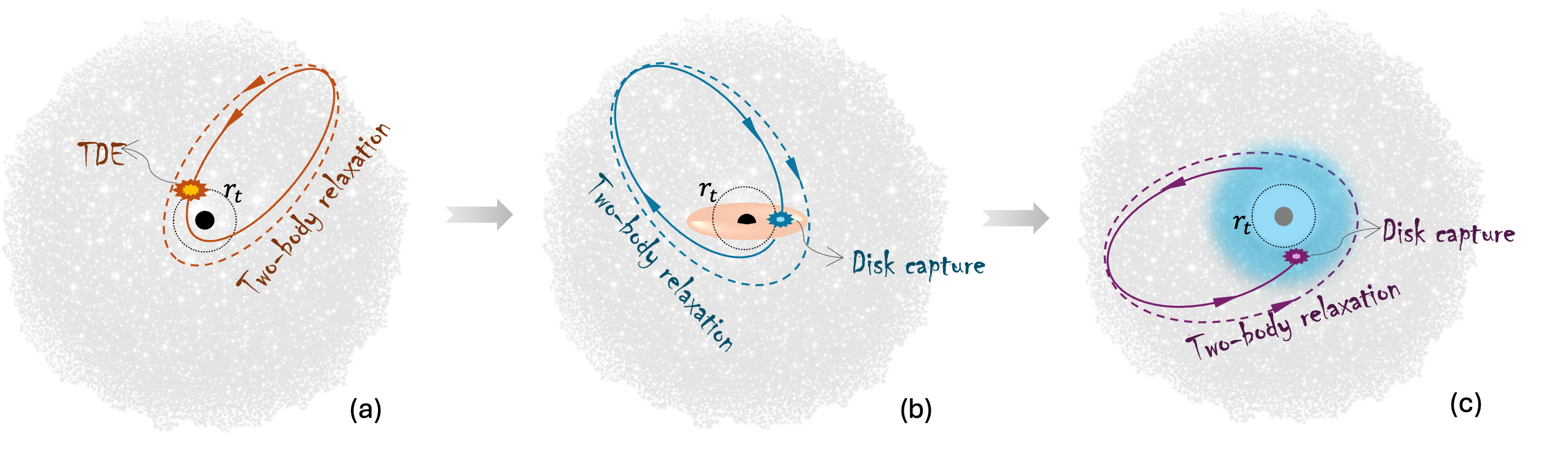}
    \caption{Illustration of the scenario. \emph{Left}: early phase when two-body relaxation drives the first TDE. \emph{Middle}: the TDE debris builds up into an accretion disk that may further reduce the energy and angular momentum of incoming stars due to gas friction. \emph{Right}: TDE debris from different stars forms a quasi-spherical envelope around the IMBH, and enhances the rate at which stars feed the IMBH. Here $r_{\rm t}$ is the tidal disruption radius of a star.
    }
    \label{fig:illustration}
\end{figure*}

In this article, we extend the approach of \citet{MacLeodLin_2020ApJ...889...94M} from accretion disks to a quasi-spherical gaseous envelope around the IMBH, built up from the debris of disrupted stars, and show that the interaction between stars and this envelope enhances the mass-feeding rate beyond that from two-body relaxation alone. We describe the scenario (\S~\ref{sec:scenario}) and calculate the mass-feeding rate (\S~\ref{sec:calculations}). We present the results in \S~\ref{sec:results}. In \S~\ref{sec:discussion}, we consider other aspects of realistic clusters, such as mass segregation, core collapse, and the binary fraction. In \S~\ref{sec:implications}, we speculate on a possible connection to high-redshift BHs and to the ``little red dots'' (LRDs) discovered by JWST. Finally, \S~\ref{sec:conclusions} summarizes our conclusions.

\section{\textcolor{\revcolor}{Overview of the scenario}} 
\label{sec:scenario}

\subsection{\textcolor{\revcolor}{Repeated TDEs and formation of the gaseous envelope}}

A star can be disrupted by the central IMBH when its pericenter is within the tidal disruption radius, $r_{\rm t} \sim (M_{\rm BH}/m_\star)^{1/3} R_\star$, and its debris can circularize around the IMBH to form an accretion disk. Fig.~\ref{fig:illustration} sketches our proposed three-stage scenario for IMBH growth through repeated tidal disruption events.

\paragraph{Stage (a)} During the early assembly of the cluster--IMBH system, \textcolor{\revcolor}{stars with pericenters inside the tidal disruption radius ($r_{\rm p} < r_{\rm t}$)} are tidally disrupted by the IMBH. The stellar debris orbits the BH and undergoes stream collisions. Because the debris retains the angular momentum of the disrupted star, it tends to settle into a planar accretion disk around the IMBH, with a density peak near $r = r_{\rm t}$, and gradually diffuses outward due to viscous processes.

\paragraph{Stage (b)} When another star subsequently passes near the IMBH, it may collide with the previously formed accretion disk (composed of stellar debris from stage (a)). This collision induces geometric and gravitational drag forces that reduce the star's angular momentum and kinetic energy, making the star more susceptible to capture by the disk and eventual tidal disruption by the IMBH. Importantly, since the orbital plane of the incoming star is generally misaligned with the disk, these interactions also alter the net angular momentum of the system. As a result, the debris is expected to form a quasi-spherical envelope around the IMBH rather than a planar disk.

\paragraph{Stage (c)} This quasi-spherical envelope continues to grow as the remnants of multiple disrupted stars accumulate. Stars entering this envelope experience drag, lose angular momentum and energy, and gradually spiral inward. For modeling purposes, we assume that the envelope extends to a characteristic outer radius $r_{\rm max}$ and that its half-mass radius corresponds to the tidal disruption radius $r_{\rm t}$, a choice inspired by studies of the viscous diffusion of the remnant disk after tidal disruption \citep{ShenMatzner_2014ApJ...784...87S,vanVelzenStoneMetzger_2019ApJ...878...82V}. Here we fix $r_{\rm t}$ to the tidal disruption radius of a solar-like star. The density profile of the envelope is taken to follow a power law, $\rho \propto r^{-\gamma_{\rm env}}$, with total mass $M_{\rm env}$ and an aspect ratio $h/r \sim 1$.

{\color{\revcolor}
\subsection{Outline of the semi-analytic calculations}

The main goal of this study is to calculate the mass-feeding rate onto the IMBH once a gaseous, quasi-spherical envelope is established (``stage c'' of the scenario). Technical details of the calculations are given in \S~\ref{sec:calculations}; here we summarize the outline. 

In the absence of gas-related friction, the main mechanism that drives stars onto low-pericenter orbits is two-body relaxation \citep{BinneyTremaine_2008gady.book.....B}. The related mass-feeding rate is the subject of the classical ``loss-cone'' problem \citep[e.g.,][]{FrankRees_1976MNRAS.176..633F,LightmanShapiro_1977ApJ...211..244L,CohnKulsrud_1978ApJ...226.1087C,MagorrianTremaine_1999MNRAS.309..447M}. We first recap these fundamental calculations in \S~\ref{sec:calculations:recap}.

With the gaseous envelope, the gas--star interaction exerts frictional forces on the star, reducing its energy and angular momentum. Within the lifetime of the envelope, the star may gradually spiral inward and eventually contribute to the mass feeding of the IMBH. This ``disk-capture'' scenario was studied by \citet{MacLeodLin_2020ApJ...889...94M}, who effectively redefined the ``loss cone'' to include not only stars that are tidally disrupted but also stars that may be captured by the SMBH accretion disk (or the gaseous envelope in our context). Our calculations are based on those in \citet{MacLeodLin_2020ApJ...889...94M}, with several differences: (1) we consider a quasi-spherical, geometrically thick envelope around an IMBH; (2) we further redefine the loss cone by adding tidal capture effects \citep{PressTeukolsky_1977ApJ...213..183P}; (3) we consider the mass spectrum of stars, such that stars of different masses have their own loss-cone radius. These modifications change the classical loss-cone solution and are introduced in \S~\ref{sec:calculations:modifications}.

}

\section{\textcolor{\revcolor}{Calculations of the mass-feeding rate}}
\label{sec:calculations}

\subsection{Recap of the classical loss-cone theory}
\label{sec:calculations:recap}

Stars close to the central IMBH approximately follow Keplerian orbits, with specific angular momentum $L$ given by $L^2 = G M_{\rm BH} a (1-e^2)$. They are consumed by the IMBH if $r_{\rm p} \equiv a(1-e)<r_{\rm lc}$, where $r_{\rm lc} = \max(r_{\rm t}, r_{\rm g})$ is the loss-cone radius (and $r_{\rm g} \equiv 2 GM_{\rm BH}/c^2$ is the Schwarzschild radius). Since $r_{\rm t}<r_{\rm g}$ is unlikely for IMBHs \citep{ChangDaiPfister_2025ApJ...980L..22C}, we take $r_{\rm lc} = r_{\rm t}$. Moreover, since most stars entering $r_{\rm lc}$ are on nearly radial orbits ($e\to 1$), $r_{\rm p} <r_{\rm lc}$ also implies $L^2 < L^2_{\rm lc} = 2 GM_{\rm BH} r_{\rm lc}$.

\subsubsection{Stellar distribution around the IMBH}

For simplicity, we assume that the stellar density follows a power law $n(r)\propto r^{-\gamma}$ \citep{BahcallWolf_1976ApJ...209..214B,FrankRees_1976MNRAS.176..633F,RomLinialSari_2023ApJ...951...14R}, and each star has the same mass $m$ and radius $R$. This power law extends to the radius of gravitational influence of the IMBH, which is defined as $r_{\rm m} = G M_{\rm BH}/\sigma_{\rm h}^2$, where $\sigma_{\rm h}$ is the characteristic velocity dispersion of stars around the IMBH. To relate $\sigma_{\rm h}$ to $M_{\rm BH}$, we adopt the $M_{\rm BH}$--$\sigma$ relation of \citet{KormendyHo_2013ARA&A..51..511K}, as in \citet{MacLeodLin_2020ApJ...889...94M}, assuming that it extends to the IMBH regime. Within $r_{\rm m}$, the density profile is thus $n(r)= n_{\rm h} (r/r_{\rm m})^{-\gamma}$. 

We also define the specific binding energy, $\mathcal{E} = -E = -v^2/2+\psi(r)$, and the dimensionless angular momentum, $\mathcal{R} = L^2/L_{\rm c}^2$.
Here $\psi(r) = -\Phi(r)$, where $\Phi$ is the gravitational potential field, and $\mathcal{E} \sim GM_{\rm BH}/(2r)$ for stars within $r_{\rm m}$; $L_{\rm c}(a)$ is the circular angular momentum for an orbit with radius $a$, and $L_{\rm c}^2 \sim (GM_{\rm BH})^2/(2\mathcal{E})$ near the BH. Recall that for the loss cone, $L_{\rm lc}^2 = 2 G M_{\rm BH} r_{\rm lc}$, and we define $\mathcal{R}_{\rm lc} = L_{\rm lc}^2/L_{\rm c}^2$. The distribution function of the stars is \citep{MagorrianTremaine_1999MNRAS.309..447M,MacLeodLin_2020ApJ...889...94M}
\begin{align}
    f(\mathcal{E}) = (2\pi\sigma_{\rm h}^2)^{-3/2} n_{\rm h} \frac{\Gamma(\gamma+1)}{\Gamma(\gamma-1/2)} \left(\frac{\mathcal{E}}{\sigma_{\rm h}^2} \right)^{\gamma-3/2}. \label{equ:DF}
\end{align}
Here (and only here) $\Gamma$ is the Gamma function. The velocity dispersion is radius-dependent \citep{MagorrianTremaine_1999MNRAS.309..447M}; within the IMBH's gravitational influence, it is $\sigma^2 (r) = G M_{\rm BH}/[(1+\gamma) r]$.

Stars located outside the sphere of influence of the IMBH are less relevant in this context, as they have a low probability of diffusing into the loss cone. For example, high-precision $N$-body simulations by \citet{RizzutoNaabRantala_2023MNRAS.521.2930R} found that most TDEs ($>95\%$) occur for stars within the Bahcall--Wolf cusp. This can also be shown with an analytic argument based on the full-loss-cone filling rate for stars outside $r_{\rm m}$, but inside the core radius $r_{\rm c}$ \citep[cf. Fig.~1 of][]{HeggieHutMineshige_2007PASJ...59L..11H}. The velocity dispersion of the core is $\sigma_{\rm c} \sim r_{\rm c} (G\rho_{\rm c})^{1/2}$ (where $\rho_{\rm c}$ is the core density). For isothermal profiles, $\sigma_{\rm c}^2 \sim G M_{\rm BH}/r_{\rm m}$. These relations imply $r_{\rm m}^3 \rho_{\rm c}/M_{\rm BH} \sim (r_{\rm m}/r_{\rm c})^2$. The full-loss-cone rate for stars at $r_{\rm m}<r<r_{\rm c}$, according to \citet{Merritt_2013degn.book.....M}, is $\dot N \sim N \cdot (\sigma_{\rm c}/r) \cdot (L_{\rm lc}/L_{\rm c})^2$, where $N \sim r^3 \rho_{\rm c}/m_{\star}$ is the number of enclosed stars. Combining the relations above, we find that $\dot N \sim [(\sigma_{\rm c}^3/Gm_\star) \cdot r_{\rm lc}/r_{\rm m}] \cdot (r_{\rm m}/r_{\rm c})^2$, where the term in the square brackets is the loss-cone filling rate \emph{inside} $r_{\rm m}$, so the contribution from outside $r_{\rm m}$ is suppressed by a factor of $(r_{\rm m}/r_{\rm c})^2$. Since $(r_{\rm m}/r_{\rm c})^2\sim (M_{\rm BH}/M_{\rm cl})^{1/2} \ll 1$ \citep[][where $M_{\rm cl}$ is the mass of the cluster]{HeggieHutMineshige_2007PASJ...59L..11H}, neglecting the outer population is justified. 

\subsubsection{Cohn--Kulsrud solution}

The distribution function of stars can evolve as a function of time $t$ and phase-space parameters ($\mathcal{E}$ and $\mathcal{R}$ for our simplified case), governed by the Fokker--Planck equation \citep{Merritt_2013degn.book.....M}, which includes advection and diffusion terms of $\mathcal{E}$ and $\mathcal{R}$. Near the loss cone, the relative change in $\mathcal{R}$ is larger than that in $\mathcal{E}$, so we drop the $\mathcal{E}$ dependence \citep{CohnKulsrud_1978ApJ...226.1087C},
\begin{align}
    \left( \frac{\partial f}{\partial t} \right)_{\rm c} & = -\frac{\partial }{\partial \mathcal{R}} (f\langle \Delta \mathcal{R} \rangle) + \frac{1}{2} \frac{\partial^2 }{\partial \mathcal{R}^2} (f\langle (\Delta \mathcal{R})^2 \rangle). \label{equ:fokker_planck}
\end{align}
Here $(\partial f/\partial t)_{\rm c} = \partial f /\partial t + \mathbf{v}\cdot\partial f/\partial \mathbf{x} + \mathbf{a}\cdot \partial f/\partial \mathbf{v}$ represents the collisionless evolution of the distribution function. Assuming spherical symmetry and steady state, this term reduces to $v_r \partial f /\partial r$ \citep[][]{CohnKulsrud_1978ApJ...226.1087C,MagorrianTremaine_1999MNRAS.309..447M}.  Moreover, $\langle \Delta\mathcal{R} \rangle$ and $\langle (\Delta \mathcal{R})^2\rangle$ are the first- and second-order diffusion coefficients for $\mathcal{R}$, defined as the ensemble-averaged changes in $\Delta \mathcal{R} \equiv r^2 \Delta v_{\rm t}^2 /L_{\rm c}^2 $ and $(\Delta \mathcal{R})^2 \equiv r^4 (\Delta v_{\rm t}^2)^2 /L_{\rm c}^4 $ per orbital period \citep{CohnKulsrud_1978ApJ...226.1087C}. For stars in the cluster, the key physics involved here is the two-body relaxation \citep[][]{BinneyTremaine_2008gady.book.....B}. \citet{MagorrianTremaine_1999MNRAS.309..447M} provided analytic expressions for these coefficients and showed that $\langle \Delta \mathcal{R} \rangle = \frac{1}{2}\partial\langle (\Delta \mathcal{R})^2 \rangle/\partial \mathcal{R}$. This further simplifies Eq.~\eqref{equ:fokker_planck}:
\begin{align}
    v_r \frac{\partial f}{\partial r} = \frac{\partial}{\partial \mathcal{R}} \left[ \frac{\langle (\Delta \mathcal{R})^2 \rangle}{2\mathcal{R}} \mathcal{R} \frac{\partial f}{\partial \mathcal{R}} \right]. \label{equ:fokker_planck_simplified}
\end{align}

\citet{CohnKulsrud_1978ApJ...226.1087C} solved Eq.~\eqref{equ:fokker_planck_simplified} by defining a time-like variable $\tau \in [0, 1]$ that represents an orbital period of evolution, such that $v_r \partial f /\partial r \propto \partial f/\partial \tau$. This makes Eq.~\eqref{equ:fokker_planck_simplified} equivalent to a heat conduction problem on a cylinder, where some stars (``heat'') outside the loss cone (``cylinder surface'') migrate (``conduct'') into the loss cone in one orbital period of evolution ($\tau$ goes from 0 to 1). In particular, the corresponding diffusion coefficient is 
\begin{align}
    \mathcal{D} (\mathcal{E}) = \frac{1}{P(\mathcal{E})} \oint \frac{\dd r}{v_r} \frac{\langle (\Delta \mathcal{R})^2 \rangle}{2\mathcal{R}}. \label{equ:relaxation_time}
\end{align}
Here, the loop integral is taken over one orbit, and $P(\mathcal{E})$ is the orbital period (recall that $\mathcal{E}\sim GM_{\rm BH}/(2a)$). Note that $\mathcal{D}^{-1}$ is roughly the relaxation time \citep{BinneyTremaine_2008gady.book.....B}:
\begin{align}
    \mathcal{D}^{-1} \sim t_{\rm rlx} \sim \frac{0.34 \sigma^3}{G^2 m^2 n \ln (M_{\rm BH}/m)}.
\end{align}

Before diffusion, the distribution function outside the loss cone is simply $f(\mathcal{E}, \mathcal{R};\tau=0) = f(\mathcal{E})$. The flux of stars entering the loss cone after one orbital period can then be obtained from the solution to Eq.~\eqref{equ:fokker_planck} at $\tau=1$, which is \citep{CohnKulsrud_1978ApJ...226.1087C}
\begin{align}
    f_1(\mathcal{E}, \mathcal{R}) = \begin{cases}
        f(\mathcal{E}) \frac{\ln (\mathcal{R}/\mathcal{R}_0)}{\ln(1/\mathcal{R}_0) -1 +\mathcal{R}_0}, & \mathcal{R}\ge \mathcal{R}_0;\\
        0, & \mathcal{R}<\mathcal{R}_0. \label{equ:CK_solution}
    \end{cases}
\end{align}
Here $\mathcal{R}_0=\mathcal{R}_0(\mathcal{E})$ is the ``lower boundary'' in $\mathcal{R}$ to which stars can diffuse after one orbital period. It is defined as $\mathcal{R}_0 \equiv \mathcal{R}_{\rm lc} e^{-q/\xi(q)} \approx \mathcal{R}_{\rm lc} e^{-(q^2+q^4)^{1/4}}$, where $q(\mathcal{E}) \equiv P(\mathcal{E})\mathcal{D}(\mathcal{E})/\mathcal{R}_{\rm lc}(\mathcal{E})$ \citep{Merritt_2013degn.book.....M}.

Due to two-body relaxation, the root-mean-square change in angular momentum after one orbit is $\Delta L /L_{\rm c} \sim (P/t_{\rm rlx})^{1/2}$. Therefore, $q(\mathcal{E})$ can be approximated with $q \approx (\Delta L/L_{\rm lc})^2$ after one orbital period. 

\begin{figure}
    \centering
    \includegraphics[width=\linewidth]{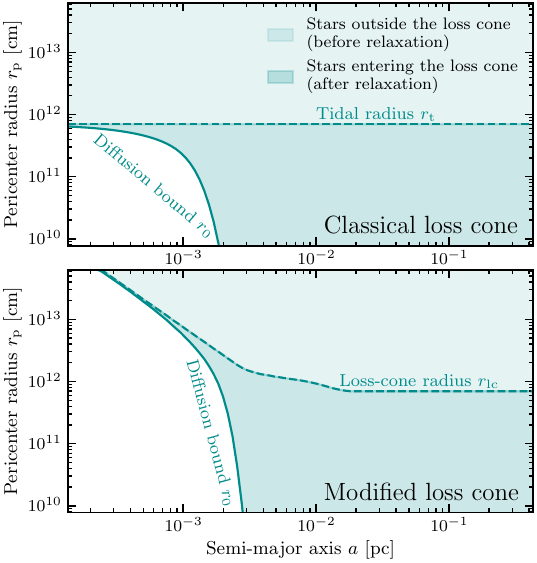}
    \caption{The classical loss-cone radius (i.e., tidal disruption radius; \emph{top}) and the modified loss-cone radius (\emph{bottom}). We also show the permitted parameter space of stellar distribution before one orbit of two-body relaxation (light shaded region), and the parameter space of stars entering the loss cone (dark shaded region) after the relaxation.
    }
    \label{fig:loss_cone_redef}
\end{figure}

The flux $\Gamma$ (event rate of stars feeding the IMBH) is the integral of $f_{1}$ (Eq.~\ref{equ:CK_solution}) inside the loss cone \citep{CohnKulsrud_1978ApJ...226.1087C,MagorrianTremaine_1999MNRAS.309..447M,Merritt_2013degn.book.....M}
\begin{align}
    \Gamma = 4\pi L_{\rm c}^2 \int \dd \mathcal{E} \int_0^{\mathcal{R}_{\rm lc}} \dd \mathcal{R} f_1(\mathcal{E}, \mathcal{R}). \label{equ:total_rates}
\end{align}
If $q\gg 1$ (i.e., $\Delta L \gg L_{\rm lc}$), two-body relaxation can fill the loss cone very efficiently; this is the so-called ``pinhole'' or ``full-loss-cone'' regime, where $\mathcal{R}_0 \to 0$. On the other hand, if $q \lesssim 1$ (i.e., $0<\mathcal{R}_0<\mathcal{R}_{\rm lc}$), two-body relaxation is inefficient, and stars can only migrate to a diffusion bound $\mathcal{R}_0$. This is illustrated in the top panel of Fig.~\ref{fig:loss_cone_redef}: before the one-period relaxation, all stars are distributed outside the loss cone, $r_{\rm p}>r_{\rm lc}$ (light shaded region); after the diffusion, some stars can enter the loss cone (dark shaded region), but are limited by a lower diffusion bound $\mathcal{R}_0$ ($r_0$ in the spatial coordinate). If we force $\mathcal{R}_0=0$, then Eq.~\eqref{equ:total_rates} will result in the ``full-loss-cone'' solution \citep{Merritt_2013degn.book.....M}. 

\subsection{Modifications to the loss cone}
\label{sec:calculations:modifications}

As proposed in our scenario of IMBH growth (Fig.~\ref{fig:illustration}), the \textcolor{\revcolor}{gaseous envelope} exerts additional drag on passing stars, leading to losses of angular momentum and energy. This provides a mechanism, in addition to two-body relaxation, for transporting stars into the loss cone. The Fokker--Planck equation now should add a new advection term of $\langle \Delta \mathcal{R} \rangle$, which invalidates the Cohn--Kulsrud solution.

However, \citet{MacLeodLin_2020ApJ...889...94M} introduced an alternative approach that effectively ``modifies'' (or ``redefines'') the loss cone without re-solving the equation. Following them, we assume that the \textcolor{\revcolor}{gaseous envelope} has a characteristic depletion lifetime, $\tau_{\rm env}$ ($=1\,\rm Myr$ in this study), during which a star completes roughly $N_{\rm orb} \sim \tau_{\rm env}/P$ orbits. The energy loss accumulates, leading to a total fractional energy loss of $N_{\rm orb} (\Delta \mathcal{E}/\mathcal{E})_{\rm d}$, where $(\Delta \mathcal{E}/\mathcal{E})_{\rm d}$ is the fractional energy loss per orbit due to gas friction. Since the pericenter distance $r_{\rm p}$ remains unchanged during this process \citep{MacLeodLin_2020ApJ...889...94M}, if $N_{\rm orb} \Delta \mathcal{E}\ge \mathcal{E} (r_{\rm p})$, the star will end up on a circular orbit with radius $r_{\rm p}$ within $\tau_{\rm env}$; it is then effectively ``captured'' by the \textcolor{\revcolor}{envelope} and will contribute to the mass accretion of the IMBH.

We therefore solve $N_{\rm orb} \Delta \mathcal{E} = \mathcal{E} (r_{\rm p})$ to obtain a critical radius $r_{\rm p,d}$, such that orbits with $r_{\rm p}<r_{\rm p,d}$ will contribute to the IMBH growth. This redefines the loss cone, such that $r_{\rm lc} = \max(r_{\rm t}, r_{\rm p,d})$. This treatment effectively absorbs the advection term in the Fokker--Planck equation into the modified loss-cone boundary, while keeping two-body relaxation as the mechanism of star migration. As a result, we can retain the Cohn--Kulsrud solution \citep{MacLeodLin_2020ApJ...889...94M}.

This treatment depends on the lifetime of the \textcolor{\revcolor}{gaseous envelope}, $\tau_{\rm env}$, which is a prescribed parameter. \textcolor{\revcolor}{As we show in \S~\ref{sec:results:rates_feeding} and discuss in detail in \S~\ref{sec:implications:bh_seeding}, the mass-feeding rate onto a $10^3\,\rm M_\odot$ or $10^4\,\rm M_\odot$ IMBH can reach $\sim 10^{-4}\,\rm M_\odot\,yr^{-1}$ even without the gaseous envelope. This rate is super-Eddington, particularly for $\lesssim10^3\,\rm M_\odot$ IMBHs, which implies that an envelope builds up. If mass is removed from the envelope at the IMBH's Eddington rate [$\sim M_{\rm BH}/(4.5\times 10^7\,\rm yr)$], the net increase in the envelope mass over $\tau_{\rm env}=1\,\rm Myr$ is $\sim 100\,{\rm M_\odot} - M_{\rm BH}/45$, which vanishes for $M_{\rm BH}\sim 4500\,\rm M_\odot$. Therefore, for $M_{\rm BH}=10^3$--$10^4\,\rm M_\odot$, the envelope can remain quasi-stationary over a characteristic lifetime of $\tau_{\rm env}=1\,\rm Myr$.
}

The bottom panel of Fig.~\ref{fig:loss_cone_redef} illustrates the modified loss-cone radius. For a star close to the IMBH, the orbital period is shorter, resulting in a larger $N_{\rm orb}$ and a larger cumulative energy loss. It is then possible that $r_{\rm p,d}>r_{\rm t}$, such that $r_{\rm lc} = r_{\rm p,d}$ deviates from the classical tidal disruption radius. The redefinition of the loss cone also changes the Cohn--Kulsrud solution (Eq.~\ref{equ:CK_solution}) and the integration region for the stellar feeding flux (dark shaded region in the bottom panel), potentially boosting the IMBH growth.

Below, we present how different effects modify the loss cone.

\begin{figure}
    \centering
    \includegraphics[width=\linewidth]{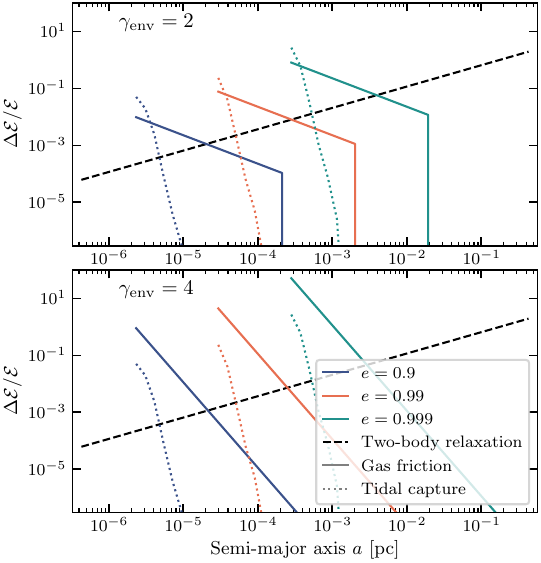}
    \caption{Fractional change in orbital energy per orbit, $\Delta \mathcal{E}/\mathcal{E}$, as a function of semi-major axis and eccentricity, for different mechanisms: two-body relaxation, gas friction, and tidal capture.  We also consider envelope profiles with $\gamma_{\rm env}=2$ (\emph{top}) or $4$ (\emph{bottom}).
    }
    \label{fig:dEoE}
\end{figure}

\begin{figure*}
    \centering
    \includegraphics[width=\linewidth]{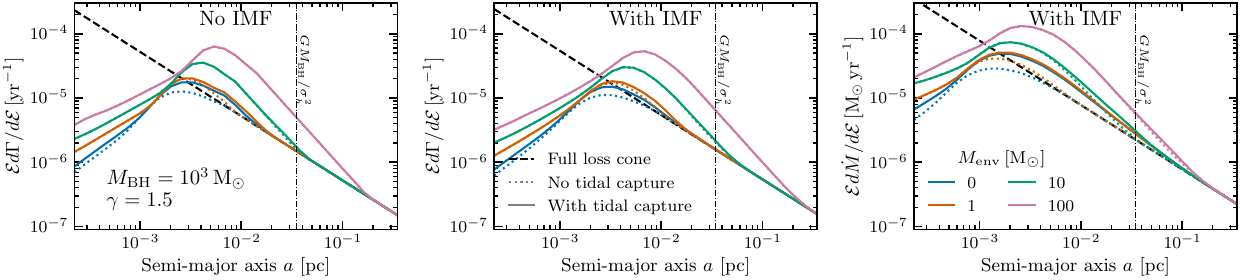}
    \caption{The stellar feeding rate onto the IMBH including gas friction from \textcolor{\revcolor}{gaseous envelopes} of various masses,
    given an IMBH of $10^{3}\,\rm M_\odot$, cluster density slope $\gamma=1.5$, and \textcolor{\revcolor}{gaseous envelope} density slope $\gamma_{\rm env}=3$. \emph{Left}: the differential feeding rate $\dd \Gamma /\dd \ln \mathcal{E}$, assuming all stars in the cluster are solar-like. \emph{Middle}: $\dd \Gamma /\dd \ln \mathcal{E}$, assuming stars follow the Kroupa IMF. \emph{Right}: the differential accretion rate $\dd \dot M /\dd \ln \mathcal{E}$, assuming the Kroupa IMF. We also show the full-loss-cone limit and the effect of tidal capture.
    }
    \label{fig:flux}
\end{figure*}

\subsubsection{Gas friction}

For a star with mass $m_\star$ and radius $R_\star$ moving through a gaseous medium, there are two sources of friction: the gravitational drag force and the geometric drag force \citep{MacLeodLin_2020ApJ...889...94M,O'ConnorBildstenCantiello_2023ApJ...950..128O}. The former arises because the star's gravity attracts the surrounding gas, whose back reaction exerts dynamical friction on the star \citep{Ostriker_1999ApJ...513..252O}. The characteristic (accretion) radius of the star is $R_a = 2 G m_\star/v^2$, where $v$ is the relative velocity \textcolor{\revcolor}{between the star and the gas}. The geometric drag is due to direct collisions of the gas with the star, and the characteristic cross section is $\pi R_\star^2$. Up to order-of-unity factors $C_{\rm g}$ and $C_{\rm d}$, the drag forces are \citep{O'ConnorBildstenCantiello_2023ApJ...950..128O}
\begin{align}
    & \mathbf{F}_{\rm g}  = -C_{\rm g} \pi R_a^2 \rho v \mathbf{v}, \nonumber \qquad \mathbf{F}_{\rm d} = -C_{\rm d} \pi R_\star^2 \rho v \mathbf{v}; \nonumber\\
    & \mathbf{F}_{\rm drag}  = - \max(C_{\rm g} \pi R_a^2, C_{\rm d} \pi R_\star^2) \rho v \mathbf{v}.
\end{align}

Since the star--gas relative velocity near the BH is essentially the orbital velocity, which is typically much larger than the escape velocity at the stellar surface, the geometric drag force dominates \citep{MacLeodLin_2020ApJ...889...94M}. gas friction changes both the energy and angular momentum of the star. For a disk with scale height $h$ (particularly for our quasi-spherical envelope, $h\sim r$), $\Delta \mathcal{E} \sim 2h (F_{\rm drag}/m_\star)$, and $\Delta L \sim -(F_{\rm drag}/m_\star)(2h/v_{\rm p}) r_{\rm p}$. Near the BH, we have $v\sim  (2 G M_{\rm BH}/r_{\rm p})^{1/2}$. 
We further define $\Delta m \equiv \pi R_\star^2 \Sigma$, the gas mass swept up by the star in one passage through the envelope, where $\Sigma = 2 h \rho_{\rm gas}$ is the surface density of the \textcolor{\revcolor}{gaseous envelope}. Then \citep{MacLeodLin_2020ApJ...889...94M}
\begin{align}
    \frac{\Delta \mathcal{E}}{\mathcal{E}} \sim  4 \frac{\Delta m}{m_\star} (1-e)^{-1}, \qquad \frac{\Delta L}{L} \sim - \frac{\Delta m}{m_\star}. \label{equ: dL/L disk}
\end{align}

\textcolor{\revcolor}{We note that the fractional changes in Eq.~\eqref{equ: dL/L disk} are extrapolated from the SMBH accretion disk configuration. In 3D spherical envelopes, the dissipation of energy and angular momentum can depend on the envelope's density profile and the local sound speed \citep{Ostriker_1999ApJ...513..252O}. As a result, Eq.~\eqref{equ: dL/L disk} can only be regarded as a simplified, order-of-magnitude estimate.
}

\subsubsection{Tidal capture}
\label{sec:calculations:tidal_capture}

\citet{PressTeukolsky_1977ApJ...213..183P} found that, \textcolor{\revcolor}{when the pericenter distance exceeds the tidal disruption radius ($r_{\rm p}>r_{\rm t}$)}, stars are not disrupted but are still tidally deformed. This deformation leads to oscillations of the star and converts some orbital energy into internal energy, causing an energy loss at each pericenter passage. For parabolic orbits, this energy loss is \citep{PressTeukolsky_1977ApJ...213..183P}
\begin{align}
    \Delta E & \sim \frac{Gm_\star^2}{R_\star} \left(\frac{M_{\rm BH}}{m_\star}\right)^2 \sum_{\ell =2}^\infty \left(\frac{R_\star}{r_{\rm p}} \right)^{2\ell + 2} T_\ell (\eta_{\rm t}). \label{equ:tidal_capture_energy_loss}
\end{align}
Here $\eta_{\rm t} \equiv [m_\star/(m_\star+M_{\rm BH})]^{1/2} (r_{\rm p}/R_\star)^{3/2}$. The factor $T_\ell(\eta_{\rm t})$ depends on the structure of the star, where the $\ell =2$ and $3$ terms dominate. \citet{PortegiesZwartMeinen_1993A&A...280..174P} give fitting formulae for $T_{\ell}(\eta_{\rm t})$ for different polytropic stellar models. For elliptical orbits, a redefined parameter $\zeta (\eta_{\rm t}, e)$, rather than $\eta_{\rm t}$ alone, is used for $T_{\ell}$ \citep{MardlingAarseth_2001MNRAS.321..398M}. Also, we have $\Delta E \to e \Delta E$ for $e<0.5$ \citep{RizzutoNaabRantala_2023MNRAS.521.2930R}.

This energy loss can be modeled as an effective drag force on the star, $\mathbf{F}_{\rm tc} \propto -\mathbf{v}/r^4$ \citep{SamsingLeighTrani_2018MNRAS.481.5436S}. \citet{RizzutoNaabRantala_2023MNRAS.521.2930R} ran $N$-body simulations and demonstrated that, with this drag force included, tidal disruption of stars occurs at a rate high enough to grow the IMBH. We also implement this effect in our loss-cone model using Eq.~\eqref{equ:tidal_capture_energy_loss}, modified for eccentric orbits as described above.

Fig.~\ref{fig:dEoE} compares the effectiveness of various mechanisms that alter orbital energy over a single orbital period, assuming an IMBH of $1000\,\rm M_\odot$ surrounded by a gaseous envelope of $10\,\rm M_\odot$, and a background stellar cluster with a density slope $\gamma = 1.5$. For the case with $\gamma_{\rm env} = 2$, a finite outer \textcolor{\revcolor}{envelope} radius of $r_{\rm max}/r_{\rm t} = 100$ is assumed; in contrast, for $\gamma_{\rm env} = 4$, the total \textcolor{\revcolor}{envelope} mass converges even as $r_{\rm max} \to \infty$, allowing the envelope to extend indefinitely.

We plot the per-period orbital energy change, $\Delta \mathcal{E}/\mathcal{E}$, as a function of semi-major axis $a$ and eccentricity $e$, for three mechanisms: two-body relaxation, gas friction, and tidal capture. The latter two mechanisms become relevant only for orbits with pericenter distances $r_{\rm p} = a(1 - e) > r_{\rm t}$, and primarily affect stars on tightly bound (small-$a$) orbits. In contrast, two-body relaxation becomes more significant for stars on wider orbits with larger $a$.

In particular, both gas friction and tidal capture can dominate over two-body relaxation for these high-energy (i.e., small-$a$) orbits, significantly enhancing the rate at which stars migrate into the loss cone and thereby the mass accretion rate onto the IMBH. This constitutes a key component of the IMBH growth scenario illustrated in Fig.~\ref{fig:illustration}.

\begin{figure*}
    \centering
    \includegraphics[width=\linewidth]{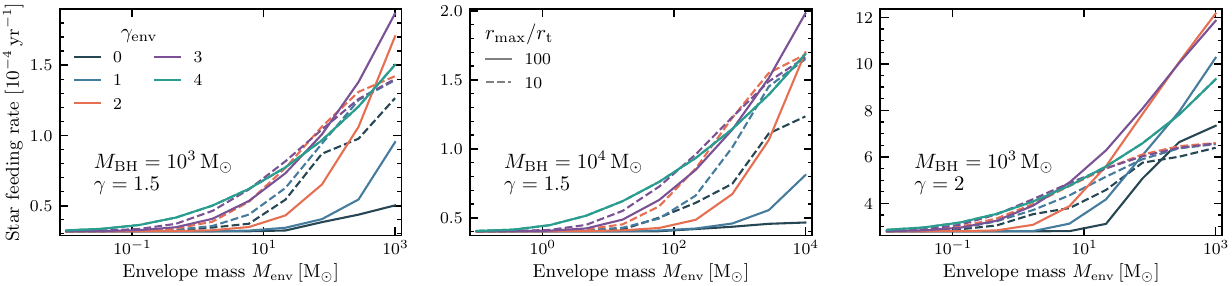}
    \hspace*{0.075in}
    \includegraphics[width=\linewidth]{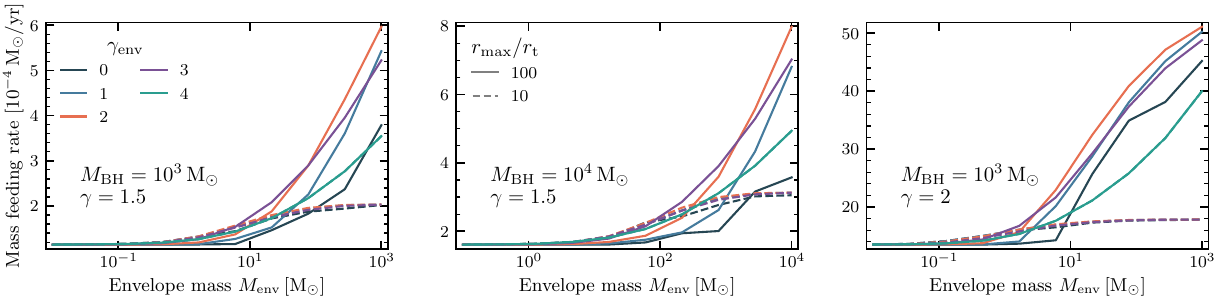}
    \caption{The stellar feeding event rate $\Gamma$ (\emph{top panels}) and mass-feeding rate $\dot M$ (\emph{bottom panels}) onto the IMBH, as a function of the \textcolor{\revcolor}{envelope} mass. For each row, we vary the IMBH mass $M_{\rm BH}$ and the cluster density profile $\gamma$ in different panels (as annotated). The rates also depend on the structure of the \textcolor{\revcolor}{gaseous envelope} (density profile $\gamma_{\rm env}$ and extension $r_{\rm max}$).
    }
    \label{fig:rates_mdisk}
\end{figure*}

\subsubsection{Mass spectrum of stars}

Real stellar populations are not ``monochromatic.'' From Eq.~\eqref{equ:CK_solution}, $f_1(\mathcal{E},\mathcal{R}) \propto f(\mathcal{E}) \propto n$ (where $n$ is the number density of stars), so $\dd \Gamma /\dd \mathcal{E} \propto n$. 

We assume that the stellar mass $m$ follows a mass spectrum $\phi (m)$, so the mean mass of stars is $\langle m \rangle = \int m \phi(m) \dd m$. For a population in which all stars have mass $\langle m \rangle$ and the same mass density profile, we denote the distribution function by $\bar f(\mathcal{E}, \mathcal{R})$, which can be obtained from Eq.~\eqref{equ:DF} for spherical, power-law clusters. For the mass bin $[m-\dd m/2, m+\dd m/2]$, the distribution function is
\begin{align}
    \dd f (\mathcal{E}, \mathcal{R}; m) = \bar f(\mathcal{E}, \mathcal{R}) \phi (m) \dd m.
\end{align} 
Here we have assumed that the distribution function (before one-orbit relaxation) has the same shape for all $m$, so $\dd f$ is simply proportional to the number density of stars in the mass bin. This $\dd f$ can be used to obtain a Cohn--Kulsrud solution, $\dd f_{1} (\mathcal{E}, \mathcal{R}; m)$, following Eq.~\eqref{equ:CK_solution}. 

We note that the post-relaxation distribution function $\dd f_1$ depends on $m$ through quantities such as $\mathcal{D}$ and $r_{\rm lc}$, because both (1) the relaxation time and (2) the tidal radius depend on mass, the latter through the stellar mass--radius relation \citep[e.g.,][]{ToutPolsEggleton_1996MNRAS.281..257T}. Integrating over the mass spectrum, we obtain the total feeding flux,
\begin{align}
    \frac{\dd \Gamma}{\dd \mathcal{E}} \to \int \frac{\dd \Gamma (m)}{\dd \mathcal{E}} \phi (m) \dd m. \label{equ:flux_with_mass_spectrum}
\end{align}
Here $\dd \Gamma (m)/\dd \mathcal{E}$ is the feeding flux calculated with the distribution function $\bar f (\mathcal{E})$ with Eqs.~\eqref{equ:CK_solution} and \eqref{equ:total_rates}, but all mass-dependent quantities are evaluated with mass $m$ (instead of $\langle m \rangle$). The mass-feeding rate is then the mass-weighted integral,
\begin{align}
    \dot M = \int \dd \mathcal{E} \int \frac{\dd \Gamma (m)}{\dd \mathcal{E}} m \phi (m) \dd m. \label{equ:mdot}
\end{align}

\section{Results}
\label{sec:results}

The numerical \textcolor{\revcolor}{calculations} are performed with a code based on the public code \texttt{NSC\_dynamics} \citep[][]{MacLeodLin_2020ApJ...889...94M}.

\subsection{Stellar feeding rates}
\label{sec:results:rates_feeding}

Fig.~\ref{fig:flux} shows the differential event and mass-feeding rates of stars onto the IMBH. For all panels, we assume a star cluster with density slope $\gamma = 1.5$ and a central IMBH with $M_{\rm BH}=1000\,\rm M_\odot$. The left panel shows the differential event rate $\dd \Gamma /\dd \ln \mathcal{E}$ for a ``monochromatic'' stellar system in which every star has $m=1\,\rm M_\odot$. The more realistic flux estimated with Eq.~\eqref{equ:total_rates} agrees with the full-loss-cone limit at large $a$ (small $\mathcal{E}$, the pinhole regime), but deviates significantly for high-energy orbits (small $a$) due to inefficient relaxation (i.e., the diffusion regime). We show curves for \textcolor{\revcolor}{envelope} masses $M_{\rm env}$ ranging from 0 to $100\,\rm M_\odot$, and compare them with cases in which tidal capture (Eq.~\ref{equ:tidal_capture_energy_loss}) is neglected. Naturally, the $M_{\rm env}=0$ case without tidal capture reduces to the classical loss cone.

We find that the loss-cone flux is elevated above the full-loss-cone limit for some low-energy orbits due to the tidal capture effect for the $M_{\rm env}=0$ case. However, this effect becomes relatively unimportant for $M_{\rm env}>0$, where gas friction dominates. Moreover, the enhancement of the flux becomes more significant for a more massive \textcolor{\revcolor}{envelope}.

The middle panel shows the effect of the mass spectrum of stars by including a Kroupa initial mass function \citep[IMF;][]{Kroupa_2002Sci...295...82K}, which is a broken power law that is $\propto m^{-0.3}$ when $0.01\,{\rm M_\odot}<m<0.08\,\rm M_\odot$, $\propto m^{-1.3}$ when $0.08\,{\rm M_\odot}<m<0.5\,\rm M_\odot$, and $\propto m^{-2.3}$ when $0.5\,{\rm M_\odot}<m<300\,\rm M_\odot$. We model the mass--radius relation of stars with the fitting relation of \citet{ToutPolsEggleton_1996MNRAS.281..257T}. However, the event-rate flux changes little when this IMF is adopted.

The right panel shows the mass accretion flux defined in Eq.~\eqref{equ:mdot}. Note that in the left panel, we assumed $m=1\,\rm M_\odot$ for all stars, so the event-rate flux (in $\rm yr^{-1}$) there equals the mass-accretion flux in $\rm M_\odot\,yr^{-1}$. This side-by-side comparison shows that the cluster with a mass spectrum has a substantially higher mass accretion flux. This can be explained by the more efficient relaxation of massive stars, which have shorter relaxation times (Eq.~\ref{equ:relaxation_time}) and sink to the center due to dynamical friction. 

The vertical dot-dashed line in Fig.~\ref{fig:flux} is the BH's radius of influence given the distribution function defined in Eq.~\eqref{equ:DF}, which also sets the lower integration bound for energy ($\sigma_{\rm h}^2$). We further integrate over the orbital energy $\mathcal{E}$ to obtain the stellar feeding rate $\Gamma$ and the mass accretion rate $\dot M$, as shown in Fig.~\ref{fig:rates_mdisk}, where the Kroupa IMF is adopted. Different columns correspond to different $M_{\rm BH}$ and cluster density slopes $\gamma$; within each panel, we vary the properties of the \textcolor{\revcolor}{gaseous envelope} around the IMBH, including its mass $M_{\rm env}$, density slope $\gamma_{\rm env}$, and extension $r_{\rm max}$. In all cases, both the stellar feeding rate and the mass accretion rate increase with the envelope mass. In particular, for $\gamma=1.5$ and $M_{\rm BH}=10^3\,\rm M_\odot$ or $M_{\rm BH}=10^4\,\rm M_\odot$, we find $\Gamma \sim 4\times 10^{-5}\,\rm yr^{-1}$ when there is no gas friction, but this rate may rise to $\Gamma \sim 2\times 10^{-4}\,\rm yr^{-1}$ if there is a \textcolor{\revcolor}{gaseous envelope} with a mass comparable to that of the IMBH. The mass accretion rates (bottom row of the figure) also follow a similar trend: $\dot M$ rises from $\sim 10^{-4}\,\rm M_\odot\,yr^{-1}$ to $\sim 6\times 10^{-4}\,\rm M_\odot\,yr^{-1}$. 

In general, a ``massive'' ($0.1\,M_{\rm BH}$ to $M_{\rm BH}$) gaseous envelope around the IMBH ``boosts'' the rates at which stars feed the IMBH by a factor of 3--5. However, this boost factor depends on multiple parameters of the BH--cluster system. For $\gamma=1.5$, the BH mass does not change the rates significantly, whereas the $\gamma=2$, $M_{\rm BH}=10^3\,\rm M_\odot$ case shows a much higher feeding rate than the corresponding $\gamma=1.5$ case. This implies that the density profile of the cluster can be important, since it changes the two-body relaxation time of the orbits.

The envelope structure also plays an important role. As $\gamma_{\rm env}$ increases from 0 to 3, the stellar feeding rates generally increase. Moreover, for a larger envelope extension $r_{\rm max}/r_{\rm t}$, the BH accretion rate is also higher, although in some cases the stellar feeding rate remains similar. \textcolor{\revcolor}{For $\gamma_{\rm env}>3$, the envelope extension $r_{\rm max}$ is no longer needed, and we find that for $\gamma_{\rm env}=4$, the mass-feeding rate can be lower than in the $\gamma_{\rm env}\lesssim 3$ cases. This can be explained by the steep density profile: most of the gas mass is then enclosed near $r_{\rm t}$, which most orbits cannot reach, so gas friction is weaker than for a more extended (``puffy'') envelope of the same mass.}

\begin{figure}
    \centering
    \includegraphics[width=\linewidth]{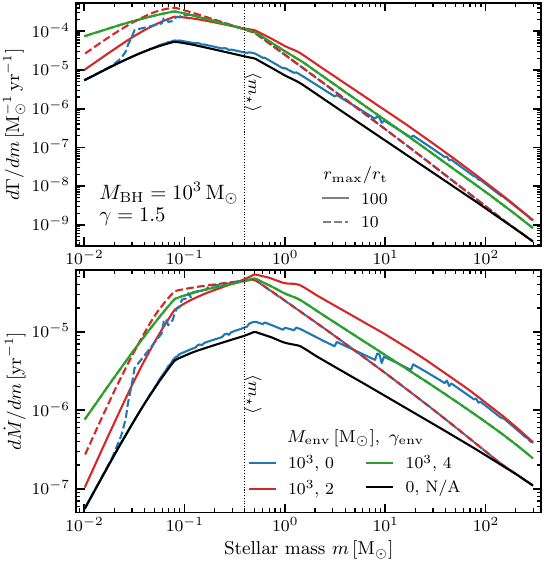}
    \caption{Contributions of stars of different masses to the IMBH feeding. \emph{Top}: contribution to the event rate $\Gamma$ evaluated with Eq.~\eqref{equ:flux_with_mass_spectrum}. \emph{Bottom}: contribution to the mass accretion rate $\dot M$ evaluated with Eq.~\eqref{equ:mdot}. Massive stars (above $\langle m_\star\rangle\approx 0.4\,\rm M_\odot$) dominate the mass-feeding rate (\S~\ref{sec:results:rates_feeding}).
    }
    \label{fig:dF_dm}
\end{figure}

Fig.~\ref{fig:dF_dm} shows the contribution of each mass bin of the mass spectrum to the total feeding rate and accretion rate, i.e., $\dd\Gamma/\dd m$ and $\dd \dot M/\dd m$. Here $M_{\rm BH}=1000\,\rm M_\odot$ and $\gamma=1.5$, while the properties of the \textcolor{\revcolor}{envelope} vary. Compared to the ``baseline'' case with $M_{\rm env}=0$, a massive \textcolor{\revcolor}{envelope} always leads to higher $\dd\Gamma/\dd m$ and $\dd \dot M/\dd m$. {\color{\revcolor}
We also find that massive stars (defined as those more massive than the IMF-averaged stellar mass, $\langle m_\star \rangle\approx 0.4\,\rm M_\odot$) dominate the mass-feeding rate. As an example, we quantify the feeding rates for the gas-free case (the black dotted line in Fig.~\ref{fig:dF_dm}): massive stars contribute $\dot M = 1.11\times 10^{-4}\,\rm M_\odot\,yr^{-1}$ ($\Gamma = 1.91\times 10^{-5}\,\rm yr^{-1}$), while less massive stars contribute only $\dot M = 2.20\times 10^{-6}\,\rm M_\odot\,yr^{-1}$ ($\Gamma = 1.23\times 10^{-5}\,\rm yr^{-1}$). Massive stars thus contribute $\sim 50$ times more than less massive ones in this case, even though the feeding event rates ($\Gamma$) are comparable. This can be explained by the fact that massive stars are more easily disrupted: main-sequence stars roughly follow $R_\star \sim (m_\star/{\rm M_\odot})^{0.6}\,{ R_\odot}$ \citep{ToutPolsEggleton_1996MNRAS.281..257T}, so that $r_{\rm t} \propto m_\star^{0.6}\cdot (M_{\rm BH}/m_\star)^{1/3} \propto m_\star^{4/15}$. The same conclusion also holds in the presence of a gaseous envelope: e.g., for the $M_{\rm env}=10^3\,\rm M_\odot$, $\gamma_{\rm env}=4$ case (the green solid line in Fig.~\ref{fig:dF_dm}), massive stars contribute $\dot M = 3.39\times 10^{-4}\,\rm M_\odot\,yr^{-1}$ ($\Gamma = 7.76\times 10^{-5}\,\rm yr^{-1}$), while less massive stars contribute $\dot M = 1.19\times 10^{-5}\,\rm M_\odot\,yr^{-1}$ ($\Gamma = 7.02\times 10^{-5}\,\rm yr^{-1}$).
}

\begin{figure*}
    \centering
    \includegraphics[width=\linewidth]{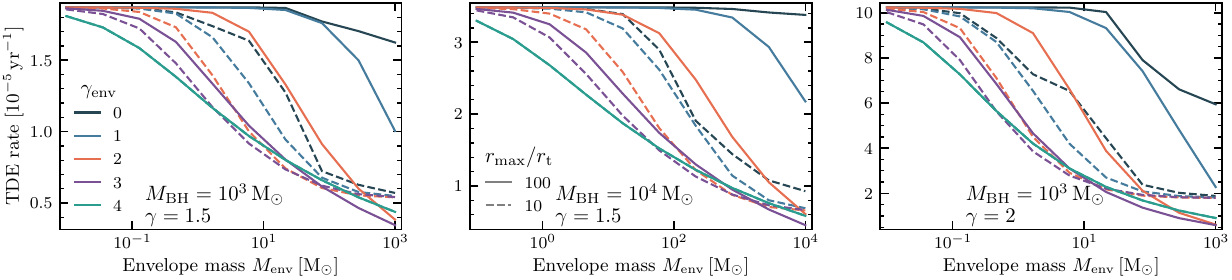}
    \caption{The observable TDE rate as a function of \textcolor{\revcolor}{envelope} mass, assuming efficient ablation of stars in the \textcolor{\revcolor}{gaseous envelope}. Like Fig.~\ref{fig:rates_mdisk}, we vary the IMBH mass and cluster density profile in different panels, while in each panel we also vary the structure of the \textcolor{\revcolor}{gaseous envelope} (density profile and extension).
    }
    \label{fig:tde_mdisk}
\end{figure*}

\subsection{Rates of tidal disruption events}

Although we have shown that, with the combined effects of gas friction, tidal capture, and two-body relaxation, stars can feed the IMBH at an elevated rate (Figs.~\ref{fig:flux}, \ref{fig:rates_mdisk}), we have not yet discussed the fate of the stars captured by the \textcolor{\revcolor}{gaseous envelope}. \citet{YaoQuataertJiang_2025ApJ...978...91Y} found that the collision between a star and a column of dense gas can ablate the star through shock heating. Using a momentum argument that compares the gas column with the material at the stellar surface, \citet{MacLeodLin_2020ApJ...889...94M} found that the outer layers of the star should be ablated well before it reaches $r_{\rm t}$, while the fate of the core can depend on its structure. Even though the star is fully embedded in our quasi-spherical \textcolor{\revcolor}{gaseous envelope} and continually collides with a high column of dense gas, it remains unclear whether it will be ablated entirely before entering the tidal radius. 

Here we consider the extreme case in which all stars trapped in the quasi-spherical \textcolor{\revcolor}{gaseous envelope} are ablated entirely, which can lead to a reduced rate of observable TDEs compared to the gas-free case \citep{MacLeodLin_2020ApJ...889...94M}. To compute the TDE rate, we use Eq.~\eqref{equ:total_rates} but update the upper limit of the integral along $\mathcal{R}$, such that $\mathcal{R}_{\rm lc} \to \mathcal{R}_{\rm t} = 2 G M_{\rm BH} r_{\rm t}/L_{\rm c}^2$. This counts the number of stars entering the tidal radius only due to two-body relaxation, but a fraction of them can be ablated by the \textcolor{\revcolor}{envelope}.

Fig.~\ref{fig:tde_mdisk} shows the TDE rate as a function of the \textcolor{\revcolor}{envelope} mass for different $\gamma_{\rm env}$, $\gamma$, and $M_{\rm BH}$. We find that the TDE rate is $\sim 10^{-5}\,\rm yr^{-1}$ for $M_{\rm BH}=1000\,\rm M_\odot$ and $\gamma = 1.5$ (left panel), but could be slightly higher for more massive IMBHs (middle panel), or significantly higher for steeper density slopes (right panel). Notably, we find that with increasing \textcolor{\revcolor}{envelope} mass, the TDE rate can drop by a factor of $\sim$3--6, depending on the structure of the \textcolor{\revcolor}{envelope}. This suggests that, even though gas friction significantly elevates the mass flux onto the IMBH, the chance of observing TDEs is largely suppressed if the ablation of stars trapped in the quasi-spherical \textcolor{\revcolor}{gaseous envelope} is efficient \citep{MacLeodLin_2020ApJ...889...94M}. 

However, the ablation of stars should still produce observable signatures in other forms. One such possibility is quasi-periodic eruptions (QPEs), which may be powered by breakout emission as stars penetrate the dense \textcolor{\revcolor}{gaseous envelope} \citep{TagawaHaiman_2023MNRAS.526...69T,LinialMetzger_2023ApJ...957...34L}. 

\section{Discussion}
\label{sec:discussion}

\subsection{Alternative view: mass feeding by ablation of stars}

We now consider an alternative view in which gas friction ablates the star during each passage through the \textcolor{\revcolor}{gaseous envelope} (rather than the star being ``captured'' as a whole), and the mass stripped from the star feeds the accretion flow. 

As shown in \S~\ref{sec:results}, the baseline contribution to the mass-feeding rate comes from the classical loss-cone filling rate. The classical full-loss-cone rate for stars with pericenters inside $r_{\rm p}$ is \citep[][]{Merritt_2013degn.book.....M}
\begin{align}
    \dot M^{\rm flc} (r_{\rm p}) & \approx k(\gamma) \frac{r_{\rm p}}{r_{\rm m}} \frac{\sigma_{\rm h}}{r_{\rm m}} M_{\rm BH}; ~~ k(\gamma)\equiv \sqrt{\frac{2}{\pi}} \frac{3-\gamma}{2-\gamma} \frac{\Gamma (\gamma+1)}{\Gamma (\gamma-1/2)}.
\end{align}
The flux entering the tidal disruption radius is $\dot M^{\rm flc}(r_{\rm t})$.

Ablation occurs when the star--gas relative velocity exceeds the escape velocity of the star, i.e., inside the ablation radius $r_{\rm d}\sim (M_{\rm BH}/m_\star) R_\star >r_{\rm t}$. The mass lost during each passage can be estimated with an energy argument, $\Delta m_{\rm gas} v_{\rm rel}^2 \sim \Delta m_{\rm gas} \cdot 2 G M_{\rm BH}/r_{\rm p} \sim \Delta m_\star \cdot 2 G m_\star/R_\star$, where $\Delta m_{\rm gas} \sim \pi R_\star^2 \Sigma$ and $\Sigma$ is the surface density of the \textcolor{\revcolor}{envelope}, so $\Delta m_\star/ m_\star \sim \pi \Sigma R_\star^2 /m_\star \cdot M_{\rm BH}/m_\star \cdot R_\star /r_{\rm p} $. The feeding rate per annulus $[r, r+\dd r]$ is therefore
\begin{align}
    \frac{\dd \dot M_{\rm feed}}{\dd r} \sim \frac{\dd \dot M^{\rm flc} (r)}{\dd r}  \frac{\Delta m_\star}{m_\star} \sim \pi k(\gamma) \frac{R_\star^3 \sigma_{\rm h}^5}{G^2 m_\star^2} \frac{\Sigma (r)}{r}.
\end{align}
Here we have used $\sigma_{\rm h}^2 \sim G M_{\rm BH}/r_{\rm m} \sim G M_{\rm cl}/R_{\rm cl}$. The feeding rate should be the integral over $[r_{\rm t}, r_{\rm d}]$, so
\begin{align}
    \dot M_{\rm feed} \approx \pi k(\gamma) \frac{R_\star^3 \sigma_{\rm h}^5}{G^2 m_\star^2} \int_{r_{\rm t}}^{r_{\rm d}} \dd r \frac{\Sigma (r)}{r}.
\end{align}

In the classical $\alpha$-disk model \citep[][]{ShakuraSunyaev_1973A&A....24..337S,NovikovThorne_1973blho.conf..343N}, the parameters $M_{\rm BH}$, $\dot M^{\rm flc} (r_{\rm t})$, and $\alpha$ determine the disk solution, e.g., $\Sigma(r) \propto r^{-p}$ (where $p=-3/2$ for the inner region, $p=3/5$ for the middle region, and $p=3/4$ for the outer region), so
\begin{align}
    \dot M_{\rm feed} \approx \frac{\pi k(\gamma)}{p} \frac{R_\star^3 \sigma_{\rm h}^5}{G^2 m_\star^2} \left[\Sigma(r_{\rm t}) - \Sigma(r_{\rm d}) \right].
\end{align}
Adopting $\dot M_{\rm BH} = \dot M^{\rm flc}(r_{\rm t})$, $M_{\rm BH}=1000\,\rm M_\odot$, $\sigma_{\rm h} = 50\,\rm km\,s^{-1}$, and $\gamma=1.5$, we obtain $\dot M_{\rm BH}/\dot M_{\rm Edd} \sim 500$, i.e., highly super-Eddington. The additional feeding rate depends on the disk solution (here we assume $\alpha=0.01$): for the inner region, $\dot M_{\rm feed}/\dot M_{\rm Edd} \sim 7.5$; for the middle region, $\dot M_{\rm feed}/\dot M_{\rm Edd} \sim 10.6$; for the outer region, $\dot M_{\rm feed}/\dot M_{\rm Edd} \sim 26.9$.

We also estimate the photon trapping radius, at which $r/|v_r|\sim h(r)/c\cdot \kappa_{\rm T}\Sigma(r)/2$. Here $h(r)$ is the scale height of the disk. Solving this equation, we obtain
\begin{align}
    r_{\rm pt} \approx & 10^{11}\,{\rm cm}\, \alpha^{-2/19}  \left(\frac{M_{\rm BH}}{1000\,{\rm M_\odot}}\right)^{-23/19} \left(\frac{\sigma_{\rm h}}{50\,{\rm km\,s^{-1}}} \right)^{120/19}.
\end{align}
For comparison, $r_{\rm t}\sim 7\times 10^{11}\,{\rm cm}\, (M_{\rm BH}/10^3\,{\rm M_\odot})^{1/3}$ for a solar-type star, which is comparable to the photon trapping radius.

\subsection{An estimate of the \textcolor{\revcolor}{envelope} mass}
\label{sec:discussion:disk_mass}

In \S~\ref{sec:results}, we treat the \textcolor{\revcolor}{envelope} mass as a free parameter and study its effect on the BH accretion rate (Fig.~\ref{fig:rates_mdisk}) and TDE rate (Fig.~\ref{fig:tde_mdisk}). Here we analytically estimate the steady-state \textcolor{\revcolor}{envelope} mass, for which the mass supplied by disrupted stars either enters the BH's event horizon or is ejected by BH feedback. 

From Fig.~\ref{fig:flux}, we find that $\dd \Gamma /\dd \ln \mathcal{E} = \dd \Gamma/\dd \ln a$ peaks and can be approximated by $\min[a/a_{\rm c},(a/a_{\rm c})^{-1}]\Gamma_{\rm c}$, where $a_{\rm c}$ is the characteristic semi-major axis of the stars feeding the IMBH and $\Gamma_{\rm c}$ is the characteristic rate. We also assume that the characteristic mass of stars feeding the IMBH is $m_\star$.

For an \textcolor{\revcolor}{envelope} with mass $M_{\rm env}$ and characteristic radius $r_{\rm env}$ (i.e., the radius at which the gas becomes rotationally supported), the characteristic rate at which mass reaches the BH is $\dot M_{\rm BH} \sim (r_{\rm g}/r_{\rm env})^{1/2} M_{\rm env} \alpha \Omega( r_{\rm env}) $, where $\alpha$ is the viscosity parameter of the \textcolor{\revcolor}{envelope} \citep{ShakuraSunyaev_1973A&A....24..337S}, $\Omega(r) = (GM_{\rm BH}/r^3)^{1/2}$ is the Keplerian frequency, and the $\propto r^{1/2}$ prefactor accounts for mass loss in outflows \citep{BlandfordBegelman_1999MNRAS.303L...1B}. The mass outflow rate can be parametrized by the mass-loading factor $\eta$, such that $\dot M_{\rm outflow} = \eta \dot M_{\rm BH}$. The equilibrium state implies that $\Gamma_{\rm c} m_\star \sim \dot M_{\rm BH} + \dot M_{\rm outflow} = (1+\eta) \dot  M_{\rm BH}$. 

The angular momentum of the \textcolor{\revcolor}{envelope} comes from the orbital angular momenta of the disrupted stars. Given the characteristic $a_{\rm c}$, we have the corresponding angular momentum $|\mathbf{L}_{\rm c}| \propto a_{\rm c}^{1/2}$. The net angular momentum of the \textcolor{\revcolor}{envelope}, however, is the vector sum of contributing angular momenta. Since the individual angular momenta are randomly oriented, the net specific angular momentum is roughly $L_{\rm net} \sim |\mathbf{L}_{\rm c}|/N_\star^{1/2}$, where $N_{\star}$ is the number of disrupted stars. This further implies that $r_{\rm env}^{1/2} \sim a_{\rm c}^{1/2}/N_\star^{1/2}$. Combining these two relations and noting that $M_{\rm env} \sim N_\star m_\star$, we obtain 
\begin{align}
    \frac{M_{\rm env}}{m_\star} & \sim \left[\frac{\Gamma_{\rm c}}{(1+\eta)\alpha \Omega (a_{\rm c})} \left(\frac{a_{\rm c}}{r_{\rm g}}\right)^{1/2} \right]^{1/3},
\end{align}
and $M_{\rm env}/m_\star \sim 10$ for $(1+\eta)\alpha=0.1$, $\Gamma = 10^{-4}\,\rm yr^{-1}$, $M_{\rm BH}=10^3\,\rm M_\odot$, and $a_{\rm c} = 0.005\,\rm pc$. From the distribution $\dd \Gamma /\dd \ln m$ in Fig.~\ref{fig:dF_dm} (the lower panel), we find $m_\star \sim 1\,\rm M_\odot$, while it can reach $\sim 10\,\rm M_\odot$ for some cases where massive stars dominate the mass-feeding flux to the IMBH. As a result, a rough estimate of the \textcolor{\revcolor}{envelope} mass is $M_{\rm env}\sim 10$--$100\,\rm M_\odot$. As Figs.~\ref{fig:rates_mdisk} and \ref{fig:tde_mdisk} show, such an \textcolor{\revcolor}{envelope} mass still makes a noticeable difference, boosting the feeding rate by a factor of $\sim 2$.

\subsection{Mass segregation and core collapse}

\begin{figure}
    \centering
    \includegraphics[width=\linewidth]{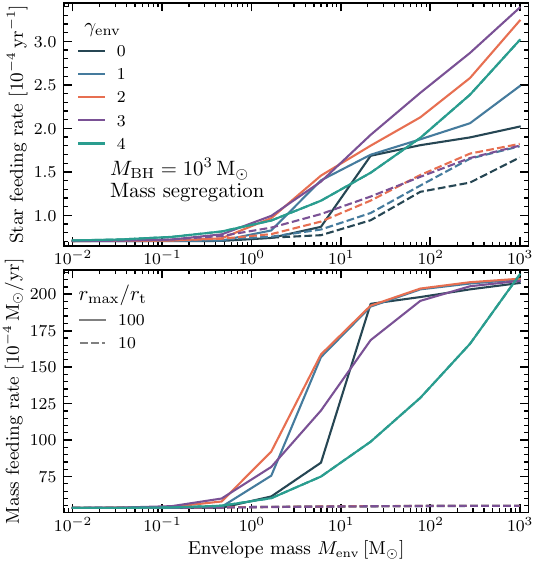}
    \caption{The impact of mass segregation on the stellar feeding rate (\emph{top}) and the IMBH accretion rate (\emph{bottom}), as a function of the \textcolor{\revcolor}{envelope} mass. Here we use a model similar to \citet{AlexanderHopman_2009ApJ...697.1861A}. In each panel we also vary the density profile and the extension of the \textcolor{\revcolor}{gaseous envelope}.
    }
    \label{fig:mass_segregation}
\end{figure}

We now consider other dynamical processes of the cluster, like mass segregation, which arises because massive stars have shorter relaxation times (Eq.~\ref{equ:relaxation_time}). As a result, ``heavy'' stars have steeper density profiles than ``light'' ones \citep{BahcallWolf_1977ApJ...216..883B}. Simulations also found that mass segregation can occur already during the early stages of cluster assembly \citep{GuszejnovMarkeyOffner_2022MNRAS.515..167G}. Effectively, segregation makes the mass spectrum of stars near the IMBH more top-heavy, boosting the IMBH accretion rate, since massive stars dominate the accretion (Fig.~\ref{fig:dF_dm}). A steeper density profile can also boost the mass accretion rate, as shown in Fig.~\ref{fig:mass_segregation}.

However, in the \citet{BahcallWolf_1977ApJ...216..883B} scenario, the density slope $\gamma$ lies only between 3/2 and 7/4, so heavy stars do not deviate much from light ones. \citet{AlexanderHopman_2009ApJ...697.1861A} found that when the relaxation coupling factor is low (including the case of the Kroupa IMF), the motion of heavy stars is dominated by scattering with light ones (i.e., dynamical friction), such that they migrate to the center even more efficiently. In this ``strong mass segregation'' regime, $2<\gamma< 11/4$ holds for heavy stars. 

This possibility is explored in Fig.~\ref{fig:mass_segregation}. Taking $\gamma = \gamma(m)$ (rather than a constant), we assume $\gamma=3/2$ for $m<5\,\rm M_\odot$, $\gamma = 5/2$ for $m\ge 100\,\rm M_\odot$, and $\gamma$ rises linearly with mass for $ 5\,{\rm M_\odot} \le m < 100\, \rm M_\odot$. Compared with the constant-$\gamma$ case (Fig.~\ref{fig:rates_mdisk}), we find that both the stellar feeding rate $\Gamma$ and mass-feeding rate $\dot M$ are elevated. In particular, the mass accretion rate is boosted by a factor of $\sim 50$ even without gas friction. With different models of the \textcolor{\revcolor}{gaseous envelope} around the IMBH, we find there is an additional boost factor of $\sim 3$ in $\dot M$ for $M_{\rm env}\gtrsim 10\,\rm M_\odot$ and $r_{\rm max}/r_{\rm t} = 100$. However, the contribution of gas friction is much weaker for $r_{\rm max}/r_{\rm t}=10$, since the \textcolor{\revcolor}{gaseous envelope} is then too compact to interact efficiently with stars.

Another related process is core collapse, driven by the negative heat capacity of star clusters \citep{Lynden-BellWood_1968MNRAS.138..495L}. This process proceeds until it is halted by dynamical heating from hard binaries forming at the cluster center. Unlike all the processes discussed above, core collapse occurs outside the IMBH's gravitational influence and represents an out-of-equilibrium dynamical evolution. The collapse is significantly accelerated in clusters with a mass spectrum of stars, such that the core-collapse timescale $t_{\rm cc}$ can be shorter than the two-body relaxation timescale $t_{\rm rlx}$ \citep{PortegiesZwartBaumgardtHut_2004Natur.428..724P,GurkanFreitagRasio_2004ApJ...604..632G}. This rapid evolution drives a substantial influx of stars toward the cluster center \citep{RantalaNaabLahen_2024MNRAS.531.3770R}, potentially enhancing the tidal disruption rate by the IMBH.

\textcolor{\revcolor}{
We also speculate that the gaseous envelope could accelerate core collapse, since gas friction and tidal disruption by the IMBH could efficiently remove hard binaries. With this heating source diminished, core collapse would proceed more rapidly, increasing the mass inflow toward the IMBH and further enhancing its growth. However, since IMBHs in gas-free clusters are known to heat the core through few-body interactions \citep{BaumgardtPortegiesZwartMcMillan_2004ASPC..322..459B,TrentiArdiMineshige_2007MNRAS.374..857T,GillTrentiMiller_2008ApJ...686..303G}, the net effect of gas friction remains unclear.
}

\subsection{Binary fraction}

\begin{figure}
    \centering
    \includegraphics[width=\linewidth]{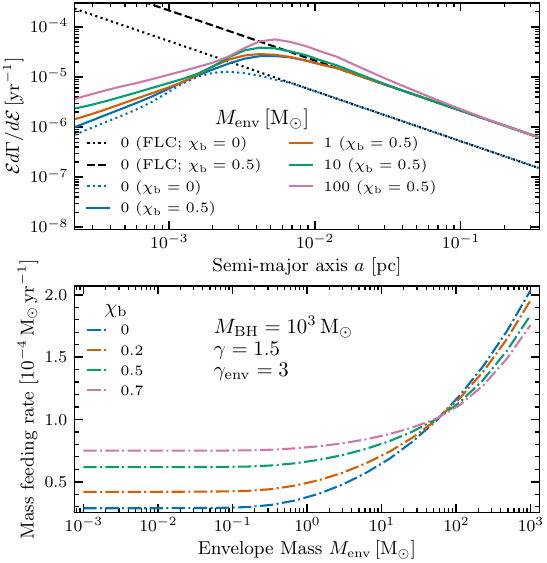}
    \caption{Impact of the binary fraction $\chi_{\rm b}$ on the stellar feeding flux and accretion rates onto the IMBH. \emph{Top}: the differential feeding flux $\dd \Gamma /\dd \ln \mathcal{E}$ with $\chi_{\rm b} = 0.5$ and various \textcolor{\revcolor}{gaseous envelope} masses, compared with the no-binary case (blue dotted line). We also show the full-loss-cone solution for these cases (black lines). \emph{Bottom}: the IMBH accretion rate as a function of $M_{\rm env}$ under different $\chi_{\rm b}$.}
    \label{fig:binary_effects}
\end{figure}

We now consider the effect of binaries in the cluster. We assume a binary fraction of $\chi_{\rm b}$ and ignore bound systems of three or more members for simplicity. The disruption of a binary near a massive BH, known as the Hills mechanism \citep{Hills_1988Natur.331..687H}, follows physics similar to that of the disruption of a single star, with the disruption radius defined as $r_{\rm t, b} \sim a_{\rm b} (M_{\rm BH}/M_{\rm b})^{1/3}$, where $a_{\rm b}$ is the semi-major axis of the binary, which we parametrize as a multiple of the stellar radius, $a_{\rm b} \sim N_{\rm b} R_\star$. With these definitions, a binary effectively behaves as a more massive ``star'' with a (much) larger ``radius'', and the ``loss cone'' for binary disruption is redefined accordingly.

The Hills mechanism leaves one star bound to the IMBH and ejects the other. This can be understood from the velocity of each star in the binary at tidal disruption, which is $v \sim v_{\rm t} \pm v_{\rm b}$, where $v_{\rm t}^2 \sim G M_{\rm BH}/r_{\rm t,b}$ and $v_{\rm b}^2 \sim G M_{\rm b}/a_{\rm b}$. The low-velocity star has a binding energy of $\mathcal{E} \sim G M_{\rm BH}/r_{\rm t,b} - (v_{\rm t}-v_{\rm b})^2/2 \sim G M_{\rm BH} /(2r_{\rm t,b}) + G M_{\rm b} /(2a_{\rm b}) \cdot [2 (M_{\rm BH}/M_{\rm b})^{1/3}-1]> G M_{\rm BH} /(2r_{\rm t,b})$, so that the star ``sinks'' inside the radius $r_{\rm t, b}$. As discussed earlier (e.g., Fig.~\ref{fig:dEoE}), the dissipation due to gas friction and tidal capture is strong enough that this star may feed the IMBH quickly.

We can estimate the strength of this binary effect in the full-loss-cone case (see Fig.~\ref{fig:flux}). The full-loss-cone flux follows $\dd \Gamma_{\rm flc}/\dd \mathcal{E} \propto f(\mathcal{E}) L_{\rm lc}^2 \propto f(\mathcal{E}) r_{\rm t}$ \citep{MagorrianTremaine_1999MNRAS.309..447M}. For the simplest case, we assume a monochromatic cluster with a binary fraction $\chi_{\rm b}$, and only one of the stars in each binary goes to the IMBH. For binary stars, we have $f \to \chi_{\rm b} f$, $r_{\rm t} \to 2^{-1/3} N_{\rm b} r_{\rm t} \sim N_{\rm b} r_{\rm t}$. As a result, the new full-loss-cone flux is $\dd \Gamma_{\rm flc}/\dd \mathcal{E} \to \dd \Gamma_{\rm flc}/\dd \mathcal{E} \cdot [(1-\chi_{\rm b}) + \chi_{\rm b} N_{\rm b}/2]$. Since $N_{\rm b}>2$, the full-loss-cone flux is enhanced.

\textcolor{\revcolor}{We also explore the effect of the binary fraction when there is a gaseous envelope around the IMBH, by assuming a monochromatic cluster made of solar-like stars, and $a_{\rm b} = 10 R_\star$. For binaries, the loss-cone radius is now $r_{\rm lc,b} = r_{\rm t,b} = (10/2^{1/3})\,r_{\rm t}$, considerably larger than the tidal disruption radius of single stars ($r_{\rm t}$). The gas friction on the binary is modeled as the sum of the forces on the individual stars, while tidal capture (\S~\ref{sec:calculations:tidal_capture}) is not considered. Single stars are treated following \S~\ref{sec:calculations:modifications}. 
} 

Fig.~\ref{fig:binary_effects} shows the mass-feeding rate with binaries included, assuming $M_{\rm BH} = 10^3\,\rm M_\odot$, $\gamma=1.5$, and $\gamma_{\rm env}=3$. The flux $\dd \Gamma /\dd \ln \mathcal{E}$ (top panel) lies significantly above the classical full-loss-cone limit (cf. left panel of Fig.~\ref{fig:flux}). The redefinition of the loss cone also affects the diffusion regime by shifting the peak in $\dd \Gamma /\dd \ln \mathcal{E}$. The \textcolor{\revcolor}{envelope} also enhances the flux, as in Fig.~\ref{fig:flux}. The bottom panel shows the mass-feeding rate onto the IMBH in this monochromatic cluster, as a function of \textcolor{\revcolor}{envelope} mass $M_{\rm env}$ and binary fraction $\chi_{\rm b}$, both of which enhance the accretion rate. Compared to the no-binary case, a reasonable $\chi_{\rm b}$ can boost the accretion rate by a factor of $\sim 3$ for low $M_{\rm env}$. \textcolor{\revcolor}{The mass-feeding rate also grows with $M_{\rm env}$. However, the relative enhancement is lower for clusters with high $\chi_{\rm b}$, since the number of single stars is reduced accordingly. This could change if the gas friction on binaries is modeled more accurately \citep[e.g.,][]{AntoniMacLeodRamirez-Ruiz_2019ApJ...884...22A}. 
}

We note that this is only a simple model, given the complexity of stellar multiplicity \citep{DucheneKraus_2013ARA&A..51..269D,OffnerMoeKratter_2023ASPC..534..275O}. Still, the model suggests that binaries can enhance the IMBH accretion rate, mainly due to the Hills mechanism and gas friction.

\section{Astrophysical implications}
\label{sec:implications}

\subsection{Early SMBH seeding and growth}
\label{sec:implications:bh_seeding}

\begin{figure}
    \centering
    \includegraphics[width=\linewidth]{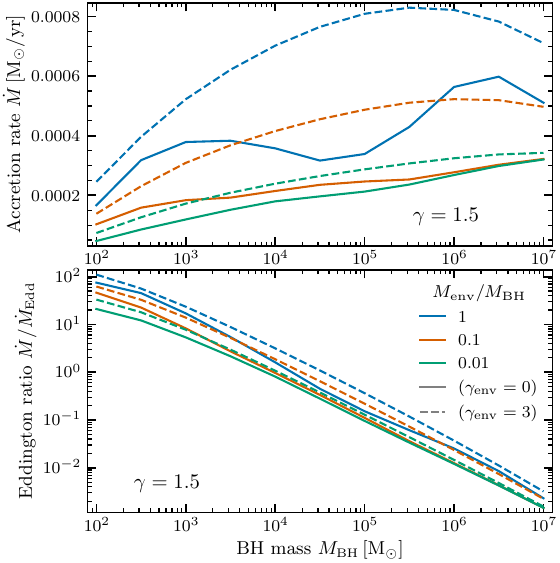}
    \caption{The IMBH/SMBH accretion rate as a function of the BH mass, assuming the $M_{\rm BH}$--$\sigma$ relation of \citet{KormendyHo_2013ARA&A..51..511K}. \emph{Top}: the accretion rate in physical units, assuming different $M_{\rm env}/M_{\rm BH}$ and \textcolor{\revcolor}{gaseous envelope} density profile index $\gamma_{\rm env}$. The density profile index of the cluster is assumed to be $\gamma=1.5$. \emph{Bottom}: the accretion rate relative to the Eddington accretion rate, i.e., the Eddington ratio.
    }
    \label{fig:mdot_mbh}
\end{figure}

Here we discuss the implications of this scenario for SMBH seeding and growth. As a starting point, we assume that the empirical $M_{\rm BH}$--$\sigma$ relation \citep{KormendyHo_2013ARA&A..51..511K} extends to the IMBH regime \citep{GreeneStraderHo_2020ARA&A..58..257G}. Moreover, observations \citep{ShenGreeneHo_2015ApJ...805...96S,MaiolinoScholtzCurtis-Lake_2024A&A...691A.145M} and simulations \citep{RobertsonHernquistCox_2006ApJ...641...90R,HuangDiMatteoBhowmick_2018MNRAS.478.5063H,KhoBhowmickTorrey_2025ApJ...994..172K} have found no significant redshift evolution of the $M_{\rm BH}$--$\sigma$ relation. This further allows us to extend the scenario to high-redshift seed BHs residing in young nuclear star clusters. 

With these assumptions, we investigate the BH accretion rate as a function of the BH mass in Fig.~\ref{fig:mdot_mbh}, with the density slope of the nuclear star cluster being $\gamma=1.5$ and stars following the Kroupa IMF. When $M_{\rm env}/M_{\rm BH} \ll 1$, the mass-feeding rate is $\sim 10^{-4}\,\rm M_\odot\,yr^{-1}$ with weak dependence on the BH mass (even for $M_{\rm BH}\sim 10^7\,\rm M_\odot$). With a more massive \textcolor{\revcolor}{gaseous envelope} around the BH, the BH accretion rate is enhanced by a factor of $\sim 4$. This enhancement also depends on the structure of the \textcolor{\revcolor}{gaseous envelope}, consistent with our previous findings.

Fig.~\ref{fig:mdot_mbh} also rescales the mass-feeding rate with the Eddington rate [$\approx M_{\rm BH}/(4.5\times 10^7\,\rm yr)$] in the bottom panel. Interestingly, the accretion rate is super-Eddington for $M_{\rm BH} \lesssim 10^4\,\rm M_\odot$ but sub-Eddington for SMBHs of $\sim 10^{7}\,\rm M_\odot$. Hence, this channel is important for IMBH mass growth but insignificant for the late stage of SMBH growth. This is in agreement with previous studies \citep{AlexanderBar-Or_2017NatAs...1E.147A}.

Fig.~\ref{fig:mdot_mbh} implies a possible pathway of SMBH seeding and mass growth. After the formation of the first star clusters, seed BHs ($10^2$--$10^3\,\rm M_\odot$) form in situ through runaway collisions of stars and remnant stellar-mass BHs \citep{PortegiesZwartBaumgardtHut_2004Natur.428..724P,RantalaNaabLahen_2024MNRAS.531.3770R}, which could happen at $z\sim 15$ \citep{DevecchiVolonteriRossi_2012MNRAS.421.1465D}. Once the seed BH is in the IMBH regime, tidal disruption of stars (i.e., the scenario in this paper) efficiently grows it to $\sim 10^{4}$--$10^{5}\,\rm M_\odot$ by $z\sim 10$. Later on, gas accretion during galaxy evolution dominates the growth and pushes the BHs into the SMBH regime \citep{YuTremaine_2002MNRAS.335..965Y}.

We find that the \textcolor{\revcolor}{gaseous envelope} can be optically thick, such that photons are trapped in the accretion flow, a prerequisite for super-Eddington accretion \citep{Begelman_1979MNRAS.187..237B,VolonteriRees_2005ApJ...633..624V,WyitheLoeb_2012MNRAS.425.2892W}. To verify this, we compare two characteristic timescales: the photon diffusion time $t_{\rm diff} \sim r_{\rm t} \tau/c$ and the accretion time $t_{\rm acc} \sim 1/(\alpha \Omega(r_{\rm t}))$, where $\tau \sim \kappa_{\rm T} \Sigma \sim \kappa_{\rm T} M_{\rm env} /(\pi r_{\rm t}^2)$ is the optical depth (assuming Thomson scattering) and $\alpha \sim 0.1$ is the viscosity parameter \citep{ShakuraSunyaev_1973A&A....24..337S}. The condition $t_{\rm diff} \gtrsim t_{\rm acc}$ requires $M_{\rm env} \gtrsim [\pi r_{\rm t}^2/(\alpha \kappa_{\rm T})](c/v_{\rm c}(r_{\rm t})) \sim 1.5\times 10^{-6}\,\rm M_\odot$, which is easily satisfied by even a single TDE. However, the debris of a single TDE may not accrete efficiently because of its large orbital angular momentum; in our scenario, this barrier is largely removed by repeated TDEs from a nearly isotropic stellar distribution (\S~\ref{sec:discussion:disk_mass}).

\subsection{Little red dots}

Finally, we speculate on the possible connection between this scenario and the high-redshift ``little red dots'' (LRDs) unveiled by JWST \citep{MattheeNaiduBrammer_2024ApJ...963..129M,KokorevCaputiGreene_2024ApJ...968...38K,KocevskiFinkelsteinBarro_2025ApJ...986..126K}. A significant stellar population is interpreted as an important component of LRDs \citep{LabbevanDokkumNelson_2023Natur.616..266L}. Based on this interpretation, \citet{PacucciHernquistFujii_2025ApJ...994...40P} found that stars at the center of such a dense stellar environment have a very short relaxation time, which leads to a mass accretion rate of $\sim 10^{-2}\,\rm M_\odot\,yr^{-1}$ that feeds runaway stellar mergers and eventually produces a $\sim 10^4\,\rm M_\odot$ IMBH. Our scenario could operate once the IMBH has formed, and the stellar feeding of the IMBH can be super-Eddington (Fig.~\ref{fig:mdot_mbh}). Moreover, TDEs in high-redshift, runaway-collapsing globular clusters have been proposed to explain the properties of LRDs \citep{Bellovary_2025ApJ...984L..55B}. 

Our scenario forms a gaseous envelope of half-mass radius $\sim r_{\rm t}\sim 10\,R_\odot$ around the IMBH, which is dense and optically thick. This configuration agrees with some theoretical models of the Balmer breaks of LRDs \citep{InayoshiMaiolino_2025ApJ...980L..27I,NaiduMattheeKatz_2026Natur.656..329N}. Moreover, the late stage of the quasi-spherical, low-angular-momentum envelope around the IMBH is akin to the ``quasi-star'' model \citep{BegelmanRossiArmitage_2008MNRAS.387.1649B,VolonteriBegelman_2010MNRAS.409.1022V}, which has been proposed as a promising explanation for LRDs \citep[e.g.,][]{BegelmanDexter_2026ApJ...996...48B,SunNaiduMatthee_2026OJAp....962505S,InayoshiHo_2026NatAs..10.1261I}.

\section{Conclusions}
\label{sec:conclusions}

In this study, we investigate the growth of IMBHs fed by the tidal disruption of stars. This process is largely expedited by the interaction between stars and the gaseous envelope around the IMBH, which is built up from the debris of disrupted stars (Fig.~\ref{fig:illustration}). This gaseous envelope has a typical half-mass radius of $\sim 10$--$100\,R_\odot$. Methodologically, we follow \citet{MacLeodLin_2020ApJ...889...94M} to redefine the loss cone due to gas friction and re-evaluate the feeding flux. Our main conclusions are as follows.

\begin{enumerate}
    \item Gas friction can dominate over two-body relaxation in driving stars into the TDE loss cone, enhancing the feeding flux of stars in both full-loss-cone and diffusion regimes.

    \item With gas friction, the typical stellar mass-feeding rate can reach $\sim 10^{-4}$--$10^{-3}\,\rm M_\odot\,yr^{-1}$, depending on properties of the star cluster and the \textcolor{\revcolor}{gaseous envelope}. The interaction can enhance the IMBH accretion rate by a factor of $\sim 3$--$5$.

    \item The \textcolor{\revcolor}{gas-friction} effect is more significant when the \textcolor{\revcolor}{gaseous envelope} is more extended and has a density slope $\gamma_{\rm env}\sim 3$. Moreover, massive stars in the stellar population contribute significantly to the mass-feeding rate.

    \item The observable TDE rate drops with the \textcolor{\revcolor}{envelope} mass if stars are ablated during the shock interaction inside the \textcolor{\revcolor}{gaseous envelope}. However, the ablation of stars and accretion activities of the IMBH can lead to other observational signatures, such as QPEs.

    \item Some additional factors of realistic star cluster evolution can further enhance the IMBH accretion rates.
    \begin{itemize}
        \item \emph{Isotropy of stars' orbital orientations} causes TDE streams to cancel their angular momenta, leading to a quasi-spherical shape and low angular momentum.
        \item \emph{Mass segregation} makes massive stars more concentrated near the IMBH, enhancing their probability of being captured by the \textcolor{\revcolor}{gaseous envelope}.
        \item \emph{Binaries} have a larger effective cross section and can be disrupted via the Hills mechanism, leaving one star of each disrupted binary tightly bound to the IMBH.
    \end{itemize}

    \item Assuming weak redshift evolution of the $M_{\rm BH}$--$\sigma$ relation, the BH accretion rate due to stellar disruption can reach $\sim 10^{-3}\,\rm M_\odot\,yr^{-1}$, with shallow dependence on the IMBH/SMBH mass. This implies that our scenario could play an important role in the early growth of SMBH seeds at very high redshift.

    \item The scenario naturally produces a high-column-density, optically thick gaseous envelope around an IMBH accreting at super-Eddington rates. This is consistent with some theoretical models explaining the spectral properties of high-redshift LRDs \citep{NaiduMattheeKatz_2026Natur.656..329N,BegelmanDexter_2026ApJ...996...48B}.
\end{enumerate}


\begin{acknowledgements}
      Christopher Thompson provided important guidance in developing this manuscript. We acknowledge the support of the Natural Sciences and Engineering Research Council of Canada (NSERC) [funding reference No. 568580]. The code (\url{https://github.com/yanlongastro/imbh_tde}) is based on \texttt{NSC\_dynamics} \citep{MacLeodLin_2020ApJ...889...94M}. An AI agent was used for language edits and code optimization.
\end{acknowledgements}

%
  \bibliographystyle{aa} 
  \bibliography{bib} 
\end{document}